\documentclass[twocolumn]{aastex631}
\usepackage{amsmath}


\shorttitle{CVs and short-period white dwarfs within 150 pc}
\shortauthors{Shara}

\begin{document}

\title{Cataclysmic Variables and Short-Period White Dwarfs within 150\,pc in ZTF}

\author[0000-0003-0155-2539]{Michael M. Shara}
\affiliation{Department of Astrophysics, American Museum of Natural History, Central Park West at 79th Street, New York, NY 10024, USA}
\email{mshara@amnh.org}
\correspondingauthor{Michael M. Shara}

\begin{abstract}
The Zwicky Transient Facility (ZTF) and its newly released Variability Archive (ZVAR DR1) allow a search of the 150\,pc volume surrounding the Sun for undiscovered cataclysmic variables (CVs). Of 14,379 Gaia sources in the CV region of the color--magnitude diagram north of $-31\arcdeg$, 11,732 had usable ZTF or ZVAR light curves. We searched these for outbursts and excess variability and found no secure new CV. The region contains 29 confirmed CVs and AM CVn stars. Of the 25 that are brighter than $M_G = 12.2$, the search keeps 20 as candidates. It keeps none of the 4 fainter, low-accretion-rate systems. The search therefore probes only the brighter, more variable part of the local population. Blends, spurious parallaxes, and scattered light from bright wide companions account for nearly all other flagged sources. We also vetted the ZVAR periods of 251 nearby white dwarfs and white dwarf plus main-sequence candidates. Six white dwarfs without published variability show reproducible periods of 9.70 to 124.9 minutes. The 9.70-minute signal of GALEX J122205.2+302319 is coherent over seven years. Its amplitude is more than five times the maximum estimated for the combined ellipsoidal, beaming and irradiation effects in our detached double white dwarf models.
\end{abstract}


\section{Introduction} \label{sec:intro}

Cataclysmic variables (CVs) and detached close white dwarf binaries are products of common-envelope evolution. Their space densities in the solar neighborhood test models of how binaries lose angular momentum, a crucial component of binary star evolution. \citet{Pala2020} assembled an important volume-limited sample of CVs within 150\,pc for that purpose. They derived from it the space densities of various kinds of CVs. These CVs and the closest double white dwarfs (WDs) are also predicted gravitational-wave sources for LISA. As an example, the detached WD-WD system ZTF J1539+5027 has an orbital period of just 6.91 minutes \citep{Burdge2019}.

The Zwicky Transient Facility \citep[ZTF;][]{Bellm2019,Masci2019} has observed the northern sky for more than six years. The ZTF Variability Archive \citep[ZVAR DR1;][]{Graham2026} applies a uniform period search to forced difference-image photometry of about 1.3 billion sources detected in ZTF. ZTF also provides light curves for the sources it detects, which directly record outbursts and flickering. Together, the two offer a systematic way to search the 150\,pc volume for CVs and close binaries that earlier surveys may have missed.

Our main aim was to find CVs within 150\,pc that are missing from the census. The light curves of many CVs are dominated by flickering and outbursts, for which a period search isn't necessarily the best tool. We therefore selected Gaia sources within 150\,pc, north of $-31\arcdeg$, that satisfy the color--magnitude and astrometric criteria in Section~\ref{sec:cvsearch}. We searched their ZTF light curves for outbursts and excess scatter, using ZVAR forced photometry where ZTF provides no light curve. We also used the ZVAR periods to look for close binaries among nearby white dwarfs and among the white dwarf plus main-sequence candidates of \citet{Nayak2026}.

Two recent studies cover related ground. \citet{Lin2026} used Gaia and ZTF to find 147 short-period blue compact-binary candidates, 52 of them on the white dwarf sequence. Most of their amplitudes are far larger than ellipsoidal modulation allows, so they proposed rotation as an alternative. \citet{Jestin2026} vetted Gaia DR3 variable white dwarfs with ZTF light curves and found 141 periodic candidates, 67 of them new.

Section~\ref{sec:cvsearch} describes the CV search and its recovery of known CVs. Sections~\ref{sec:data} and \ref{sec:vetting} describe the samples, data, and vetting of the period search, which are given in full in the appendices. Section~\ref{sec:six} presents six white dwarfs with short periods. Section~\ref{sec:timing} analyzes the timing of one of them, which has a period of 9.70 minutes. Section~\ref{sec:discussion} discusses both searches.

\section{A variability search for CVs} \label{sec:cvsearch}

\subsection{Sample}

\begin{figure}
\centering
\includegraphics[width=\columnwidth]{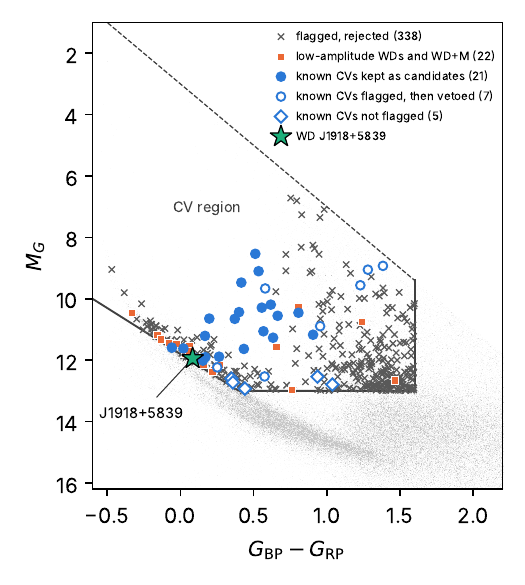}
\caption{Gaia color--magnitude diagram of the 88,652 sources searched (gray). Solid lines bound the CV region \citep[cf.][]{Abril2020}. The dashed line is the cut that removes main-sequence stars. Blue symbols are the 33 members of the reference sample in the region, including four CV candidates from VSX (Table~\ref{tab:ref}). Filled circles are kept as candidates, open circles are flagged but removed by the vetting cuts, and open diamonds are not flagged. Crosses are the other flagged sources rejected as blends, sources near bright stars, sources with doubtful astrometry, and cataloged variables of other types. Orange squares are the 22 remaining white dwarfs with low-amplitude variability, and the star is WD J191852.42+583914.09. \label{fig:cmd}}
\end{figure}

We selected Gaia DR3 sources with parallaxes larger than 6.667\,mas and measured to better than $5\sigma$, at declinations above $-31\arcdeg$, and with BP and RP photometry. We kept those that lie below the line $M_G = 3 + 4\,(G_{\rm BP}-G_{\rm RP})$. This cut removes most main-sequence stars and giants from the sample \citep{Gaia2018HRD} and leaves 387,397 sources. We analyzed all of them with parallaxes measured to better than $10\sigma$, $G < 20.5$ and $G_{\rm BP}-G_{\rm RP} < 2.2$ (84,982 sources). We added those with parallaxes measured to between 5 and $10\sigma$ that fall in the CV region defined below (3,670 sources). The CV region is $G_{\rm BP}-G_{\rm RP} < 1.6$, $M_G < 13$ and $M_G < 11.8 + 3.0\,(G_{\rm BP}-G_{\rm RP})$. It lies above and redward of the white dwarf sequence and below the main sequence (Figure~\ref{fig:cmd}; \citealt{Abril2020}). It contains 14,379 of the 88,652 sources. CVs whose light is dominated by the donor star, such as SS Cyg and AE Aqr, lie on or above the main sequence and are outside the CV search region.

\subsection{Light curves and selection}

For each source, we took the light-curve statistics of the ZTF DR24 object catalog at IRSA within 2\arcsec\ of the Gaia position propagated to epoch 2020.0. In each band, we kept the ZTF object with the largest number of good epochs and required at least 20. Of the 88,652 sources, 66,260 have such statistics, and 11,580 of the 14,379 in the CV region do. We flagged two kinds of variability. The first requires the difference between the median and the brightest magnitude to exceed 1.0\,mag in both $g$ and $r$. The second requires the ratio of the rms of the light curve to the median photometric error to exceed that of other sources of the same magnitude by more than four standard deviations in both bands (Appendix~\ref{app:cv}). For sources with statistics in only one band, we used the stricter single-band criteria described in Appendix~\ref{app:cv}. In the CV region, 388 sources were flagged, 32 by the outburst condition and 387 by the scatter condition (31 by both).

The other 2,799 sources in the CV region ($14{,}379 - 11{,}580$) have no usable ZTF statistics. Of these, 2,206 have a Gaia neighbor within 5\arcsec\ that is less than 2\,mag fainter, with a median separation of 2\farcs0, so ZTF does not resolve them. For all 2,799, we requested ZVAR forced photometry, which measures the flux at the catalog position whether or not ZTF detected the star. ZVAR matched 1,812, but only 152 have 50 or more epochs with a flux measurement. We scored those 152 with the outburst criteria for forced photometry given in Appendix~\ref{app:cv}, using individual epochs and nightly medians. In total, 11,732 of the 14,379 sources in the CV region (81.6\%) have a usable light curve. The missing 18\% are not a random subset. Of the 2,647 sources without a light curve, 78\% are close pairs and 63\% lie within 10\arcdeg\ of the Galactic plane.

\subsection{Vetting} \label{sec:cvvetting}

We classified the 388 flagged sources in order of priority (Table~\ref{tab:cvclass}). Known CVs are the members of the reference sample of Section~\ref{sec:recovery}, and other variables come from SIMBAD and the AAVSO International Variable Star Index \citep[VSX;][]{Watson2006}. We then removed blends, which are the most common contaminant, sources near bright stars, which are a subtler one, and sources with doubtful astrometry. In a first version of the vetting, we removed only blends, and not sources near bright stars. Ten unexplained sources then remained: three looked like CV candidates, and seven were white dwarfs with large-amplitude variability but no period. Each of the ten lies 6\farcs0 to 10\farcs5 from a star with $G = 9.1$ to 10.9 whose parallax agrees with its own to within 0.52\,mas. Each is therefore likely to be a white dwarf in a wide binary with a bright main-sequence star. Its apparent variability is consistent with light scattered from the companion, which changes with seeing and with the star's position on the detector. LAMOST DR11 \citep{Cui2012} has a spectrum for one of the ten, Gaia DR3 2559885724862898304, but the fiber was offset by 5\arcsec\ and recorded the companion, an F9 dwarf with $T_{\rm eff} = 5706$\,K. SDSS DR18 has spectra of none of the ten. We therefore rejected any source with a star brighter than $G = 12$ within 15\arcsec.

\begin{deluxetable}{lc}
\tablecaption{Classification of the 388 flagged sources in the CV region\label{tab:cvclass}}
\tablehead{\colhead{Class} & \colhead{Number}}
\startdata
Known CVs, AM CVn stars and CV candidates & 27 \\
Other cataloged variables & 50 \\
Blends (neighbor within 5\arcsec, $\Delta G < 2$) & 213 \\
Star with $G < 12$ within 15\arcsec & 55 \\
Doubtful astrometry & 20 \\
Remaining & 23 \\
\enddata
\tablecomments{Classes are assigned in the order listed. Known CVs are members of the reference sample (Table~\ref{tab:ref}) flagged in the ZTF statistics. V627 Peg, flagged only in ZVAR photometry, is not counted here. Doubtful astrometry means Gaia RUWE $> 1.4$ or a parallax measured to less than $10\sigma$ accuracy.}
\end{deluxetable}

These three cuts (blends, a star with $G<12$ within 15\arcsec, and doubtful astrometry) remove real CVs as well as contaminants. Seven of the 27 flagged confirmed CVs and AM CVn stars (28 flagged reference objects including one VSX candidate) fail one of these cuts (Section~\ref{sec:recovery}), and an unknown CV could too. We therefore also inspected all 288 sources in these three classes that are not known CVs ($213+55+20$ in Table~\ref{tab:cvclass}). Only one of them has a night more than 1\,mag brighter than its median in both bands. It lies 13\farcs5 from a star of $G = 9.4$, has RUWE 5.0, and stayed bright for the whole of the first ZTF season. We interpret this brightening as a likely calibration artifact caused by the bright star. None of the 20 sources with doubtful astrometry shows an outburst. The 10th to 90th percentile range of the magnitudes in each of their light curves is below 0.53\,mag. The strongest periodic signal among them, in Gaia DR3 3087677797555248768, folds into a light curve with two unequal minima at 366 minutes, typical of a contact binary. With RUWE 5.5, it is probably a background system with a spurious parallax. A CV without outbursts whose variability resembles that of these contaminants would still be missed, and the recovery rate of Section~\ref{sec:recovery} includes that loss.

The 50 other cataloged variables are 23 eclipsing binaries, 15 variable white dwarfs (four of them ZZ Ceti stars) and 12 others, three of them young stars. The 23 remaining sources are white dwarfs or white dwarfs with M dwarf companions according to SIMBAD, which gives spectral types for 21 of them, mostly DA. We have not verified that each type rests on a spectrum good enough to exclude weak Balmer emission, so an unrecognized CV among them cannot be ruled out. Of these 23 remaining sources, five are ZZ Ceti stars or variable white dwarfs in \citet{Guidry2021}, two have DA+M spectral types, and one is listed in SIMBAD as an eclipsing binary. Their variability is small, with 10th to 90th percentile ranges of at most 0.43\,mag. Only one of the 23 remaining sources, the ZZ Ceti star WD J191852.42+583914.09 (Gaia DR3 2143272965142309888; $T_{\rm eff} = 10{,}960$\,K; \citealt{GentileFusillo2021}), shows an outburst. \citet{Guidry2021} found this outburst in ZTF DR3 photometry as a flux increase of about 150\% that decayed over about ten days. This is far larger and longer than the outbursts that Kepler recorded in other ZZ Ceti stars \citep{Bell2015,Hermes2015}. In DR24, the star brightened by 1.17\,mag in $g$ in less than a day on 2019 October 7 and returned to quiescence about eight days later. On no other night in 7.6 years is it more than 0.2\,mag above quiescence. This is what a small dwarf nova outburst of a CV dominated by its white dwarf would look like. Pulsation does not exclude accretion, since accreting white dwarfs such as the CV GW Lib also pulsate. We nevertheless do not count the star as a new CV, because \citet{Guidry2021} reported the event and interpreted the star as an outbursting ZZ Ceti variable. Only spectroscopic follow-up can establish whether it is accreting.

One other object, SDSS J125236.44+562413.9, has a single $g$ epoch 1.0\,mag above its median, but an $r$ epoch 2.5 hours later is at its normal level, so we regard it as an artifact.

The ZVAR light curves of the 152 sources without ZTF statistics flag eight sources. One is the known dwarf nova V627 Peg. The other seven are close pairs with neighbors of $G = 11.9$ to 14.7 within 3\farcs2, pairs with Gaia RUWE of 4 to 6 whose variability appears only in the $r$ band, or, in one case, a star with a proper motion of 260\,mas\,yr$^{-1}$. That star shows the fading artifact of ZVAR forced photometry described in Section~\ref{sec:vetting}.

\subsection{Recovery of known CVs} \label{sec:recovery}

To measure the recovery rate we need a reference sample of known CVs that does not depend on our flags. We took the union of five lists: the 42 CVs of \citet{Pala2020}; the 23 CVs and AM CVn stars of \citet{Rodriguez2025}, a 150\,pc sample selected from eROSITA X-ray and Gaia data and verified spectroscopically; the CVs of the \citet{Ritter2003} catalog in its last edition (7.24, 2016), cross-matched to Gaia DR3; all SIMBAD objects of type CV or nova with a parallax above 6\,mas; and all VSX entries of CV types within 3\arcsec\ of a source in our parent selection, which already requires a parallax above 6.667\,mas. We excluded five SIMBAD entries of type CV whose published classifications favor detached white dwarf plus M dwarf binaries or white dwarfs rather than established CVs. FS Cet (Feige 24) is DA+dM \citep{Koester2009}; CC Cet (PG 0308+096) is a detached DA+dMe system \citep{Saffer1993}; GD 245 is DA2+M3--5 \citep{Schmidt1995}; Lan 159 is DA5.5 \citep{Lepine2011}; and 2MASS J07323341+7241408 (FBS 0726+728) is DA \citep{Vincent2024}, from Gaia XP spectra. Lan 159 and FBS 0726+728 are both listed in the catalog of \citet{Downes1997}, which may explain their SIMBAD type. The white dwarf spectral classifications of these two objects, particularly the low-resolution Gaia XP classification of FBS 0726+728, do not by themselves rule out very weak accretion; neither is treated as a confirmed CV in our recovery sample. After applying the Gaia selection of Section~\ref{sec:cvsearch} to the combined reference list, 33 lie in the CV region north of $-31\arcdeg$. We count as confirmed the 29 that appear in \citet{Pala2020}, \citet{Rodriguez2025}, \citet{Ritter2003} or SIMBAD, namely 28 CVs and the AM CVn star GP Com. The other four, ZTF18aacdxxf, HS 0819+2033, Gaia14ado and ASASSN-23go, are CV candidates in VSX without a published spectroscopic classification. Table~\ref{tab:ref} lists all 33, and the recovery statistics below use only the 29 confirmed systems. Most of the other members of the reference sample lie south of $-31\arcdeg$. SS Cyg and AE Aqr lie above the main-sequence cut. V379 Vir and V355 UMa have DR3 parallaxes of 6.47 and 6.62\,mas, just beyond 150\,pc. Two AM CVn stars of \citet{Rodriguez2025}, 1eRASS J101328.7$-$202848 and 1eRASS J131246.1$-$232133, lie between the white dwarf sequence and the CV region.

\begin{deluxetable*}{lccccl}
\tablecaption{Known CVs and AM CVn stars in the CV region north of $-31\arcdeg$\label{tab:ref}}
\tablehead{\colhead{Name} & \colhead{$G$} & \colhead{$M_G$} & \colhead{RUWE} & \colhead{Lists} & \colhead{Outcome}}
\startdata
V884 Her & 13.83 & 8.53 & 1.15 & PKSV & kept \\
IP Peg & 14.67 & 8.93 & 1.45 & PKSV & vetoed (RUWE) \\
U Gem & 13.90 & 9.05 & 2.41 & PRKSV & vetoed (RUWE) \\
V893 Sco & 14.56 & 9.10 & 1.13 & PRKSV & kept \\
EX Hya & 13.25 & 9.47 & 1.08 & PRKSV & kept \\
AM Her & 14.28 & 9.56 & 2.80 & PKSV & vetoed (RUWE) \\
Gaia J051903.99+630340.4 & 14.99 & 9.66 & 1.14 & PV & vetoed ($G<12$ star) \\
V2051 Oph & 15.37 & 10.19 & 1.08 & PRKSV & kept \\
VV Pup & 15.95 & 10.29 & 1.07 & PRKSV & kept \\
QZ Vir & 15.94 & 10.43 & 0.96 & PRKSV & kept \\
MR Ser & 16.05 & 10.45 & 1.11 & PKS & kept \\
HT Cas & 16.31 & 10.55 & 1.00 & PKSV & kept \\
ASASSN$-$14dx & 15.20 & 10.64 & 1.02 & PKSV & kept \\
V627 Peg & 15.64 & 10.65 & 1.19 & PKSV & kept (ZVAR) \\
ST LMi & 16.18 & 10.89 & 1.42 & PRKSV & vetoed (RUWE) \\
VY Aqr & 16.82 & 11.06 & 1.01 & PKSV & kept \\
V2301 Oph & 16.61 & 11.17 & 1.09 & PKSV & kept \\
GW Lib & 16.47 & 11.21 & 1.01 & PRKSV & kept \\
AR UMa & 16.24 & 11.27 & 1.06 & PKSV & kept \\
ZTF18aacdxxf & 17.43 & 11.59 & 0.99 & V & kept \\
GP Com & 15.93 & 11.62 & 1.05 & RSV & kept \\
V455 And & 16.03 & 11.63 & 1.07 & PKSV & kept \\
GD 552 & 16.42 & 11.89 & 1.04 & PKSV & kept \\
WZ Sge & 15.18 & 11.90 & 1.04 & PKSV & kept \\
1RXS J105010.3$-$140431 & 17.14 & 11.95 & 1.08 & PRKSV & kept \\
EZ Lyn & 17.79 & 12.01 & 1.03 & PKSV & kept \\
SDSS J102905.24+485515.2 & 18.10 & 12.23 & 1.01 & PSV & vetoed (blend) \\
V3101 Cyg & 17.70 & 12.53 & 0.99 & PSV & vetoed (blend) \\
Gaia14ado & 18.34 & 12.54 & 2.86 & V & not flagged \\
SDSS J125044.42+154957.3 & 18.20 & 12.60 & 1.05 & PRKSV & not flagged \\
1eRASS J054726.9+132649 & 18.33 & 12.72 & 1.00 & R & not flagged \\
ASASSN$-$23go & 18.11 & 12.79 & 4.52 & V & not flagged \\
HS 0819+2033 & 16.11 & 12.93 & 1.14 & V & not flagged \\
\enddata
\tablecomments{Ordered by $M_G$. Lists: P, \citet{Pala2020}; R, \citet{Rodriguez2025}; K, \citet{Ritter2003}; S, SIMBAD; V, VSX. Outcome is what a search without prior knowledge would do with each object: kept as a candidate, flagged but removed by a vetting cut, or not flagged. V3101 Cyg is TCP J21040470+4631129. ZTF18aacdxxf, HS 0819+2033, Gaia14ado and ASASSN-23go are CV candidates in VSX without published spectroscopic classifications. They are excluded from the recovery statistics.}
\end{deluxetable*}

All 33 objects of the reference sample have usable light curves. V627 Peg has one only in ZVAR, because a star of $G = 15.0$ lies 2\farcs6 away. Its ZVAR light curve shows the 2021 superoutburst. Of the 29 confirmed systems, 27 are flagged, and the vetting cuts then remove seven. U Gem, AM Her, IP Peg and ST LMi have RUWE of 1.42 to 2.80, SDSS J102905.24+485515.2 and V3101 Cyg are blends, and Gaia J051903.99+630340.4 lies 6\farcs8 from a star of $G = 9.6$. A search without prior knowledge would therefore keep 20 of the 29 (69\%) as candidates.

The recovery depends strongly on luminosity. All 25 confirmed CVs and AM CVn stars more luminous than $M_G = 12.2$ are flagged and 20 are kept (80\%; one-sided 95\% binomial lower bound 62.5\%). They include six WZ Sge-type dwarf novae, WZ Sge, GD 552, EZ Lyn, V455 And, GW Lib and 1RXS J105010.3$-$140431, which show no outburst in the ZTF data and are flagged by their variability in quiescence. Of the four fainter confirmed CVs, two are flagged, but both are blends and are therefore not kept. The other two, the polar SDSS J125044.42+154957.3 and the magnetic period bouncer 1eRASS J054726.9+132649 found by \citet{Rodriguez2025}, are not flagged. Neither are three of the VSX candidates, all fainter than $M_G = 12.5$. These are low-accretion-rate systems, the population that X-ray selection finds and optical surveys tend to miss \citep{Rodriguez2025}. Our search is not sensitive to them.

\subsection{An illustrative, conditional limit on undiscovered CVs} \label{sec:limit}

The search found no secure new CV. The recovery rate of Section~\ref{sec:recovery} measures how often a known CV survives the selection; it does not measure how often an unknown one would be recognized once it survives. Any limit on undiscovered CVs therefore rests on two assumptions. First, undiscovered systems must be as detectable as known systems, conditional on having usable photometry. The known ones were often found because they vary and may be easier to detect than those still missing. Second, a CV among the 23 remaining sources of Section~\ref{sec:cvvetting} must have been recognized; only spectroscopy can establish whether this is true. We adopt these assumptions for an illustrative calculation and restrict it to CVs brighter than $M_G = 12.2$ that satisfy the Gaia color--magnitude and other parent-sample cuts. We additionally assume that the 85.8\% light-curve availability among the 8,110 sources in this part of the CV region applies to undiscovered CVs. The search keeps 80\% of the 25 confirmed systems, all of which have usable light curves. With zero secure new detections, the Poisson 95\% upper limit on the expected number of undiscovered systems in this selected region is $-\ln(0.05)/(0.858\times0.800)=4.4$, or 5.6 if the lower binomial bound on the recovery rate is used instead. The latter is a sensitivity calculation, not a simultaneous confidence limit. The geometric volume within 150\,pc and north of $-31\arcdeg$ is $1.07\times10^7$\,pc$^3$. Dividing by this volume gives a characteristic upper-limit density of $4.1\times10^{-7}$\,pc$^{-3}$ (or $5.2\times10^{-7}$\,pc$^{-3}$ using the lower recovery rate). These are 8.5\% and 11\% (or 11\% and 14\%) of the published CV space densities of \citet{Pala2020} and \citet{Rodriguez2025}, respectively. These comparisons indicate the scale of the potential missing population. They are not a formal constraint on the total Galactic midplane density. The published densities include population and scale-height corrections, while our estimate uses a geometric volume and a restricted color--magnitude region. Our recovery sample also includes one AM CVn star, GP Com. For fainter CVs, systems outside the parent selection, and CVs that vary less than the known systems, this calculation sets no useful limit.

\section{The ZVAR period search: samples and data} \label{sec:data}

Our second search used the periods listed in ZVAR DR1 to look for close binaries and other periodic variables among nearby white dwarfs.

\subsection{Targets}

We drew targets from two samples. The first (WD150) contains 112 ZVAR sources within 150\,pc, based on Gaia DR3 parallaxes \citep{Gaia2023}. Each has a ZVAR best period between 5 and 330 minutes and passes the ZVAR significance cuts ($z \geq 7$ and $\sigma_{\rm FAP} \geq 7$). Here $z$ is the height of the ZVAR periodogram peak in standard deviations above the periodogram mean, and $\sigma_{\rm FAP}$ is the Gaussian-equivalent significance corresponding to the false-alarm probability that ZVAR calibrates under a white-noise null hypothesis \citep{Graham2026}. Of these, 75 lie on the white dwarf sequence of the Gaia color--magnitude diagram, and 37 lie between the white dwarf and main sequences. The second sample contains 143 white dwarf plus main-sequence (WD+MS) candidates from the 100\,pc catalog of \citet{Nayak2026} that have significant ZVAR periods. Four objects appear in both samples, leaving 251 targets. We took effective temperatures, surface gravities, and masses for the white dwarfs from \citet{GentileFusillo2021}.

\subsection{ZVAR photometry}

ZVAR DR1 provides forced photometry on ZTF difference images at a fixed Pan-STARRS1 position \citep{Graham2026}. We downloaded the $g$ and $r$ light curves for every target and comparison star. ZVAR gives barycentric time stamps. As a check for J1222+3023, we converted the IRSA observation times to barycentric dynamical time at mid-exposure using astropy and the Gaia coordinates. The median ZVAR minus recomputed mid-exposure time is 2.4\,s for matched exposures. We removed epochs without a flux measurement and epochs flagged as unreliable by the ZTF exposure-quality bitmask (\texttt{infobits}). We subtracted the median magnitude separately for each field, CCD quadrant and observing season to reduce zero-point offsets. Seasons are separated by gaps of more than 60 days. We reject epochs with magnitude errors greater than five times the median error, impose a 0.003\,mag error floor, and clip only bright outliers more than five scaled median absolute deviations from the median (with a 0.005\,mag floor on the scatter); faint excursions are retained. We analyze a band only if at least 30 usable points remain.

\subsection{IRSA photometry}

Forced photometry at a fixed position has a weakness for nearby white dwarfs. Many of them have proper motions large enough to carry them away from the forced position over the 5.37-year archive baseline. We therefore also used the ZTF public light curves from the NASA/IPAC Infrared Science Archive (IRSA), which come from PSF fits at the detected position in each epoch. We kept only detections within 1\arcsec\ of the Gaia DR3 position propagated to the epoch of each observation. This follows a moving star and rejects neighbors. We converted the IRSA times, which mark the start of each 30\,s exposure, to barycentric dynamical time at mid-exposure. The two reductions use the same images with different photometry, so their agreement checks the photometric reduction rather than providing independent observations.

\subsection{Comparison stars}

We built two control samples of stars with no significant ZVAR period. The white dwarf controls are 872 \citet{GentileFusillo2021} white dwarfs within 150\,pc with at least 50 ZVAR epochs, drawn to match the Gaia $G$ distribution of the WD150 targets. The WD+MS controls are 918 \citet{Nayak2026} candidates in ZVAR without a significant ZVAR period. Of the 1,790 controls, 168 have fewer than 30 usable points in both bands and 3 have unreadable files. This leaves 1,619 usable controls (807 white dwarfs and 812 WD+MS candidates), every one of which was analyzed with exactly the same code as the targets.

\section{Period vetting} \label{sec:vetting}

\subsection{Periodogram statistic}

For each band we computed a generalized Lomb--Scargle periodogram \citep{Lomb1976,Scargle1982,ZechmeisterKurster2009} from 0.08 to 288.5 cycles per day. We masked the frequencies that ZVAR DR1 excises because of the window function \citep{Graham2026}. We expressed peak heights as
\begin{equation}
Z = \frac{N-3}{2}\,\frac{p}{1-p},\label{eq:zstat}
\end{equation}
where $N$ is the number of points and $p = 1 - \chi^2(f)/\chi^2_0$ is the normalized periodogram power. Here $\chi^2(f)$ is the chi-square of a weighted least-squares fit of a sinusoid plus a constant at frequency $f$, and $\chi^2_0$ that of a constant alone \citep{ZechmeisterKurster2009}. With this normalization, $Z$ is the $F$ statistic for adding the two sinusoid parameters to the constant model, and at a single fixed frequency, for independent Gaussian errors with the correct relative weights and no previous detrending or clipping, it follows an $F$ distribution with 2 and $N-3$ degrees of freedom. The mean of that distribution is $(N-3)/(N-5)$, which is close to 1 for any $N$ of interest here, so $Z$ is roughly independent of $N$ for pure noise. This is not the distribution of the maximum over a frequency search, and our preprocessing and correlated ZTF noise further invalidate a direct analytic significance calculation. We therefore set detection thresholds empirically.

\subsection{Thresholds from comparison stars}

We divided each light curve at a season boundary near the midpoint in number of observations, and analyzed the two chronological halves separately. Each half must contain at least 30 usable observations and span at least 30 days. A real, coherent signal should be reproducible in both halves (Section~\ref{sec:classes}). We call their periodograms the half-data periodograms. This is a test of temporal reproducibility, not independent confirmation of a candidate initially identified in the same data.

We set two thresholds separately for the two comparison samples. For each control, we take the larger of the highest unmasked full-data peak statistics in the available bands. The 99th percentile of these values is $Z_{\rm full}$. For the half-data threshold, we use the comparison star's ZVAR seed frequency. In each band we take the smaller of the two half-data $Z$ values at the peak refined near that frequency, then the larger of these statistics across the bands; the 99th percentile over controls is $Z_{\rm half}$. The two thresholds are 101.6 and 28.2 for white dwarf targets, and 132.8 and 41.2 for WD+MS targets. For targets in both samples we use the higher thresholds.

These primary thresholds are conservative. Excluding controls whose seed frequencies fall in ZVAR-excised or other known sampling-alias bands lowers the thresholds; we used the lower thresholds only as a sensitivity test.

\subsection{Classes} \label{sec:classes}

We assigned each target to the first applicable class in the order A, B, Bp, C, D, E, F, G, H, (see below), testing each condition in either usable band. We denote the ZVAR candidate frequency by $f_{\rm ZVAR}$. The full-data frequency matches $f_{\rm ZVAR}$ if they differ by at most $\delta f=\max(1/T,3\sigma_f)$, with $T$ the time span of the data and $\sigma_f$ the formal uncertainty of the highest peak. We estimate the frequency uncertainty of a sinusoidal fit as $\sigma_f=\sqrt{6/N}\,\sigma_{\rm res}/(\pi T A)$, where $\sigma_{\rm res}$ is the residual standard deviation and $A$ is the fitted semi-amplitude. In each half we refine a peak independently near $f_{\rm ZVAR}$; for the phase comparison, we fit both halves at the same refined full-data frequency. The formal phase uncertainty in cycles is estimated as $\sigma_A/(2\pi A)$, using the semi-amplitude error propagated from the weighted least-squares covariance matrix. We combine the two errors in quadrature and compare phase differences modulo one cycle.\par
Class A requires (1) that the highest unmasked full-data peak match $f_{\rm ZVAR}$ and reach $Z_{\rm full}$; (2) that both halves reach $Z_{\rm half}$ near $f_{\rm ZVAR}$; (3) that the half-data frequencies agree within three times their combined uncertainty; and (4) that the wrapped phase difference be smaller than three times its combined uncertainty, which must itself be less than 0.1 cycle. Class B meets the first three conditions but not the fourth. Class Bp meets the first two but fails the frequency-agreement test; class C meets only the first. For classes D and E the highest full-data peak reaches $Z_{\rm full}$ and lies at $2f_{\rm ZVAR}$ or $f_{\rm ZVAR}/2$ (within $2\delta f$ or $\delta f$, respectively). In D, the peak near $f_{\rm ZVAR}$ also reaches $Z_{\rm full}$; in E it does not. Class F has significant power near $f_{\rm ZVAR}$, but does not meet the preceding criteria. Class G has a significant highest peak offset from $f_{\rm ZVAR}$ by one or two solar or sidereal cycles per day, within $\delta f+0.002$ cycles per day. Class H meets none of the preceding criteria; the ZVAR candidate is not reproduced by our classification.

We tested the frequency-agreement tolerance with injected signals. The robust scatter of their half-data frequency errors matches the formal errors, but the distribution has heavier tails than a Gaussian. Of 562 half-data measurements, 96.8\% lie within $3\sigma$ of the injected frequency, against 99.73\% for a Gaussian, and the shortfall is largest at long periods. Widening the tolerance to the empirical 99.73\% point moves four more targets into class A and removes none of the six objects discussed below.

We also computed the ratio $z_{2P}$ of the fitted fundamental amplitude to its formal uncertainty when fitting harmonics at twice the refined period. We compared the depths of alternate minima when the light curve is folded on twice the period, since unequal minima identify the true period of a double-humped signal. This test correctly recovers the 95.3-minute spin of the magnetic white dwarf WD J1616+5410, for which ZVAR reports half the spin period \citep{Manser2023}.

\subsection{Second reduction and a proper-motion artifact}

We checked every candidate for spectral-window aliases and contaminating neighbors, and we reran the full analysis on the IRSA light curves (Appendix~\ref{app:irsa}). For 56 of the 57 class A and B targets, the highest IRSA peak lies at the ZVAR frequency.

The comparison exposed an artifact of forced photometry. In ZVAR, the long-term brightness drift of the controls correlates strongly with proper motion (Spearman $\rho = 0.89$), while in IRSA it does not ($\rho = 0.06$). Above 50\,mas\,yr$^{-1}$, 97\% of controls fade over the baseline in ZVAR, against 52\% in IRSA. The fixed-position PSF fit underestimates the flux as the star moves away from its catalog position. The effect is slow, so it does not create periods of minutes to hours, but it must be removed before ZVAR light curves of nearby white dwarfs are used for long-term trends.

\subsection{Reliability and completeness}

Appendix~\ref{app:reliability} gives the details. No white dwarf comparison star reaches class A or B (0 of 807). We also randomly shuffled the magnitudes of each target's own light curve, which destroys any periodic signal (Appendix~\ref{app:reliability}). None of 502 such shuffled light curves reaches class A or B. Only 1 of the 17 comparison stars whose full-data peak passes the threshold is reproduced in both halves. We injected sinusoids, and also box-shaped eclipses, into the light curves of comparison stars (Appendices~B.2 and B.3). About half of the injected sinusoids with semi-amplitudes of 50 to 100\,mmag are recovered and none below 10\,mmag. For white dwarf hosts, recovery falls from 50\% at $G = 17$--18 to 21\% at $G = 18$--19. The injected periods start at 10 minutes, so these tests do not directly measure completeness at the 9.70-minute period of J1222+3023. Almost none of the injected eclipses is recovered by the Lomb--Scargle classification, because a narrow eclipse spreads its power over many harmonics. The search for periodic variability in the ZVAR data therefore finds large-amplitude, quasi-sinusoidal signals reliably but misses most weaker signals and most eclipses.

\section{Six white dwarfs with short periods} \label{sec:six}

\begin{figure*}
\centering
\includegraphics[width=\textwidth]{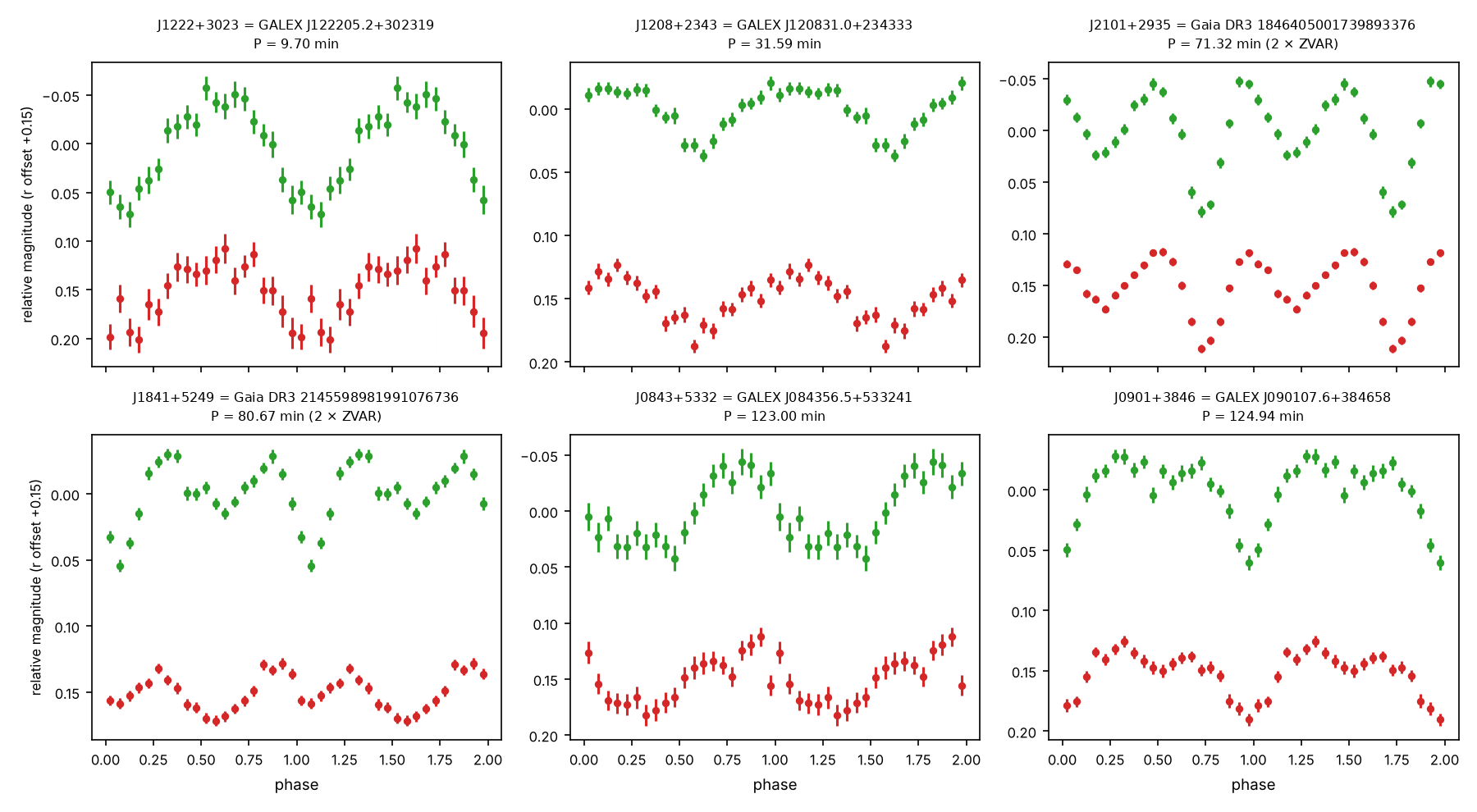}
\caption{IRSA light curves of the six WDs folded on their periods and averaged in 20 phase bins, $g$ in green and $r$ in red (offset by 0.15\,mag). Two cycles are shown. J2101+2935 and J1841+5249 are folded on twice the ZVAR period, where their alternate minima differ. Each panel is headed by the short name used in Tables~\ref{tab:props} and \ref{tab:ids}, followed by the full name. \label{fig:folded}}
\end{figure*}

Six white dwarfs within 150\,pc reach class A, pass the alias, neighbor and IRSA checks, and have no published variability (Tables~\ref{tab:props} and \ref{tab:ids}, Figure~\ref{fig:folded}). We searched their complete SIMBAD reference lists, VSX, \citet{Guidry2021}, and the machine-readable tables of \citet{Lin2026} and \citet{Jestin2026}, matching by exact Gaia DR3 source identifier where the table provides one. None appears in any of them, and the nearest entry in the \citet{Lin2026} catalog is 2.5\arcdeg\ away. None of the six has Gaia DR3 epoch photometry, so none could be in \citet{Steen2024}. For hydrogen atmospheres, all six have nominal cool temperatures (7,600 to 8,800\,K) and relatively high masses (0.78 to 0.86\,$M_\odot$). All lie well below the ZZ Ceti instability strip. Their estimated temperatures, which are model-dependent and for GALEX J090107.6+384658 rest on an uncertain atmospheric composition, therefore strongly disfavor ordinary ZZ Ceti pulsation.

\begin{deluxetable*}{lccccccccc}
\tablecaption{Properties of the six short-period WDs\label{tab:props}}
\tablehead{
\colhead{Object} & \colhead{$G$} & \colhead{$d$} & \colhead{$T_{\rm eff}$} & \colhead{$M$} & \colhead{Sp.} & \colhead{$P$} & \colhead{$A_g$} & \colhead{$A_r$} & \colhead{$A_g/A_r$} \\
\colhead{} & \colhead{(mag)} & \colhead{(pc)} & \colhead{(K)} & \colhead{($M_\odot$)} & \colhead{} & \colhead{(min)} & \colhead{(mmag)} & \colhead{(mmag)} & \colhead{}
}
\startdata
J1222+3023 & 19.02 & $141\pm6$ & $8420\pm610$ & $0.80\pm0.14$ & DA$^{a}$ & 9.699729(2) & $57\pm4$ & $36\pm5$ & $1.57\pm0.23$ \\
J1208+2343 & 18.05 & $97.7\pm1.3$ & $8810\pm390$ & $0.79\pm0.07$ & DA$^{b}$ & 31.59352(2) & $22.6\pm1.7$ & $22.1\pm2.1$ & $1.02\pm0.13$ \\
J2101+2935 & 18.12 & $84.6\pm0.8$ & $8340\pm300$ & $0.86\pm0.06$ & DA$^{c}$ & 35.65767(2) & $50.2\pm2.0$ & $33.8\pm1.3$ & $1.49\pm0.08$ \\
J1841+5249 & 18.62 & $117\pm2$ & $8660\pm620$ & $0.84\pm0.11$ & DA$^{d}$ & 40.33304(3) & $27.2\pm1.7$ & $14.1\pm1.4$ & $1.92\pm0.23$ \\
J0843+5332 & 19.44 & $138\pm6$ & $7580\pm550$ & $0.84\pm0.14$ & DA$^{a,e}$ & 122.9983(3) & $38\pm4$ & $27\pm3$ & $1.42\pm0.21$ \\
J0901+3846 & 18.09 & $87.5\pm1.2$ & $8050\pm340$ & $0.78\pm0.07$ & DC+M:$^{f}$ & 124.9371(3) & $28.4\pm2.1$ & $20.6\pm1.8$ & $1.38\pm0.16$ \\
\enddata
\tablecomments{Full names and identifiers are in Table~\ref{tab:ids}. $G$ is from Gaia DR3. $T_{\rm eff}$ and $M$ are the hydrogen-atmosphere values of \citet{GentileFusillo2021}. For J0901+3846, whose composition is uncertain, they are less secure. $P$ is the ZVAR $g$-band period refined on the full light curve. The number in parentheses is the formal error in the last digit (see Section~\ref{sec:classes} for the tails of the error distribution). $A_g$, $A_r$ and their ratio are semi-amplitudes fitted with one common frequency to the IRSA light curves, so all three come from the same reduction. A blackbody spot with a small fractional flux perturbation and small temperature contrast gives $A_g/A_r = 1.28$--1.30 at these temperatures \citep[see ZTF passbands in][]{Dekany2020,Rodrigo2020}; spots of larger contrast can give ratios from 1 to nearly 2 in the monochromatic approximation (Section~\ref{sec:nature}).}
\tablerefs{Spectral types: (a) \citet{Kleinman2013}; (b) \citet{Kilic2020}; (c) \citet{JimenezEsteban2023}, from Gaia XP spectra; (d) \citet{Vincent2024}, from Gaia XP spectra; (e) automated SDSS DR18 pipeline classification as a cataclysmic variable (Section~\ref{sec:six}); (f) as listed by SIMBAD. We could not identify the original source.}
\end{deluxetable*}

\begin{deluxetable*}{lllcc}
\tablecaption{Names, Gaia DR3 identifiers and positions of the six WDs\label{tab:ids}}
\tablehead{\colhead{Object} & \colhead{Name} & \colhead{Gaia DR3 source\_id} & \colhead{RA (J2016)} & \colhead{Dec (J2016)}}
\startdata
J1222+3023 & GALEX J122205.2+302319 & 4014980817515382016 & 12:22:05.23 & +30:23:18.7 \\
J1208+2343 & GALEX J120831.0+234333 & 4001862578644425344 & 12:08:31.02 & +23:43:33.9 \\
J2101+2935 & Gaia DR3 1846405001739893376 & 1846405001739893376 & 21:01:23.51 & +29:35:20.9 \\
J1841+5249 & Gaia DR3 2145598981991076736 & 2145598981991076736 & 18:41:11.11 & +52:49:33.8 \\
J0843+5332 & GALEX J084356.5+533241 & 1029578702520284416 & 08:43:56.51 & +53:32:40.2 \\
J0901+3846 & GALEX J090107.6+384658 & 719266799987963392 & 09:01:07.60 & +38:46:58.2 \\
\enddata
\end{deluxetable*}

The six objects differ from one another in several ways. Their amplitudes differ by a factor of two to three. Their $g/r$ amplitude ratios range from 1.0 to 1.9, while a spot of small temperature contrast on a blackbody gives 1.28 to 1.30 (Table~\ref{tab:props}). Two show strong evidence that the true period is twice the ZVAR period, and one has a waveform dominated by its first harmonic.

\textit{J1222+3023 (GALEX J122205.2+302319).} This DA white dwarf has the shortest period in the sample, 9.70 minutes, and a $g$-band semi-amplitude of 57 to 67\,mmag, depending on the reduction. The $r$-band periodogram peaks at the same frequency but stays below the conservative threshold. The signal keeps a coherent phase over seven years (Section~\ref{sec:timing}). Folded on 19.40 minutes, the alternate minima are equal (difference $0.0\sigma$), so the photometry gives no sign that the true period is twice the ZVAR period. The light curve has a first harmonic with 13\% to 32\% of the fundamental amplitude, so the waveform departs from a pure sinusoid with no detected difference between alternating cycles.

\textit{J1208+2343 (GALEX J120831.0+234333).} The period is 31.59 minutes, the semi-amplitude is about 22\,mmag in both bands, and the alternate minima are equal at twice the period. The $g/r$ amplitude ratio of $1.02\pm0.13$ lies $2\sigma$ below the value for a spot of small temperature contrast on a blackbody.

\textit{J2101+2935 (Gaia DR3 1846405001739893376).} The ZVAR period is 35.66 minutes, but power at half the frequency is significant ($z_{2P} = 6.2$) and the alternate minima differ at $4.8\sigma$. The true period is therefore probably 71.32 minutes, with a double-humped light curve. This is the only one of the six detected above the $Z_{\rm full}$ threshold in both bands. A star of $G = 17.6$ lies 2\farcs8 away, but its IRSA light curve does not show the signal.

\textit{J1841+5249 (Gaia DR3 2145598981991076736).} The ZVAR period is 40.33 minutes. Again $z_{2P}$ is large (7.7) and the alternate minima differ at $7.3\sigma$, so the true period is probably 80.67 minutes. Its $g/r$ amplitude ratio of $1.92\pm0.23$ is the largest in the sample.

\textit{J0843+5332 (GALEX J084356.5+533241).} This DA white dwarf varies with a period of 123.0 minutes and a $g$-band semi-amplitude of 38 to 43\,mmag. The automated SDSS DR18 pipeline classifies its spectrum as a cataclysmic variable. No published spectroscopic study has confirmed this label, and we could not check it because the FITS spectrum was not accessible. If it is correct, the object is an accreting system and its interpretation changes entirely.

\textit{J0901+3846 (GALEX J090107.6+384658).} The period is 124.9 minutes and the waveform is double-humped. The first harmonic has 79\% to 104\% of the fundamental amplitude, the ZVAR $r$ band peaks at the harmonic, and the amplitude changes significantly from season to season. SIMBAD lists a spectral type of DC+M:. Earlier papers treated the object as a weak-line quasar or BL Lac candidate, and the SDSS pipeline fits a quasar at $z = 4.37$. However, the Gaia parallax of $11.43\pm0.16$\,mas rules out an extragalactic source. \citet{GentileFusillo2021} give both hydrogen- and helium-atmosphere solutions for this star. The helium-atmosphere solution has $T_{\rm eff}=7877$\,K and $M=0.72\,M_\odot$, compared with 8048\,K and $0.78\,M_\odot$ for hydrogen. Both imply a cool white dwarf; Table~\ref{tab:props} lists only the hydrogen-atmosphere values for uniformity. Its CatWISE2020 photometry \citep{Marocco2021} ($W1=17.07\pm0.05$, $W2=17.46\pm0.25$) does not show a conspicuous red excess, so the uncertain M-dwarf classification needs spectroscopic verification. The double-humped waveform could come from a magnetic rotator or from ellipsoidal variation of an unseen companion at 249.9 minutes.

Two further white dwarfs show significant signals in IRSA but fall below the conservative ZVAR thresholds. Gaia DR3 271649642028459392 varies at 414.69\,s and, at 11,950\,K, lies in the ZZ Ceti strip and is probably a pulsator. It is in table A1 of \citet{Jestin2026} but is not flagged as periodic there. Gaia DR3 1860725105602831616 varies at 428.57\,s and has $T_{\rm eff} = 15{,}090$\,K and a mass of 1.16\,$M_\odot$. We list both for completeness but do not count them among the six.

\section{Timing of GALEX J122205.2+302319} \label{sec:timing}

If the 9.70-minute signal were the orbit of a detached double white dwarf, gravitational radiation would shorten the period measurably over seven years. We tested this with the IRSA $g$ light curve (691 points in nine seasons over 2,651 days) and the ZVAR $g$ light curve (484 points in six seasons over 1,865 days).

\subsection{Phase connection and aliases}

We fitted the light curve directly with a model whose phase changes quadratically with time, so that a single ephemeris must describe every season. The model magnitude at barycentric time $t$ in season $s$ is
\begin{equation}
m(t) = m_s + A_1 \sin\left[2\pi\phi(t) + \psi_1\right] + A_2 \sin\left[4\pi\phi(t) + \psi_2\right],
\label{eq:model}
\end{equation}
with the cycle count
\begin{equation}
\phi(t) = f_0\,(t-t_0) + \tfrac{1}{2}\,\dot f\,(t-t_0)^2 .
\label{eq:phase}
\end{equation}
Here $t_0$ is a fixed reference time near the middle of the data, $f_0$ is the frequency at $t_0$, $\dot f$ is its time derivative, $A_1$ and $\psi_1$ are the amplitude and phase of the fundamental, and $A_2$ and $\psi_2$ are those of the first harmonic. The period derivative is $\dot P = -\dot f/f_0^2$. Each season $s$ has its own constant magnitude offset $m_s$, which absorbs calibration differences between seasons. The offsets are nuisance parameters fitted jointly with the timing parameters; $f_0$, $\dot f$ and the fundamental phase are common to all seasons in each model. The free parameters are therefore $f_0$, $\dot f$, $A_1$, $\psi_1$, $A_2$, $\psi_2$ and one $m_s$ per season. Section~\ref{sec:models} describes the variants of this model, in which some of these parameters are fixed or allowed to differ between seasons.

\begin{figure*}
\centering
\includegraphics[width=\textwidth]{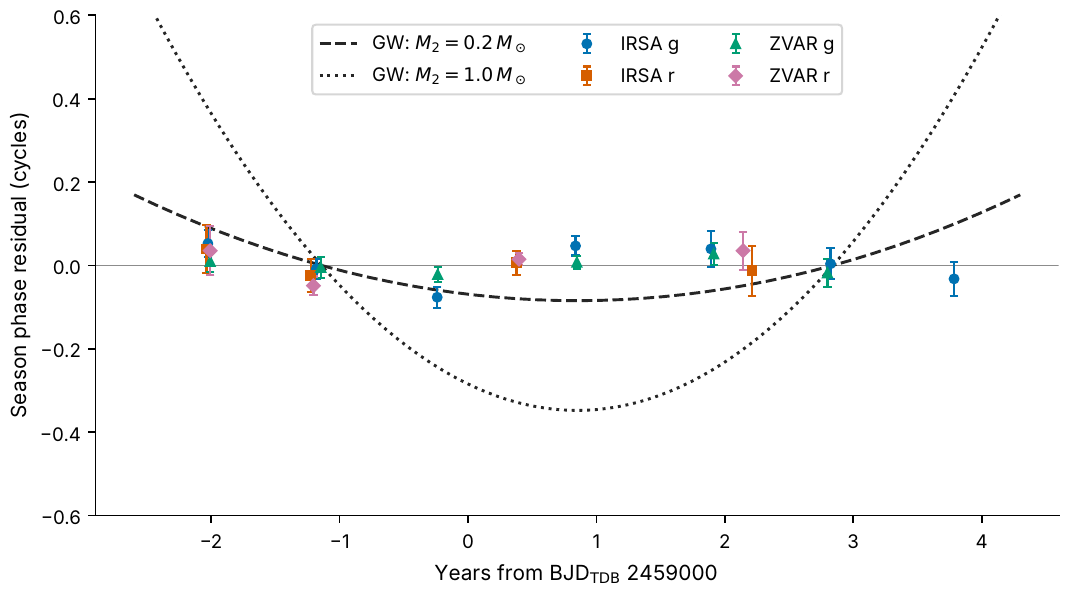}
\caption{Season phase residuals of GALEX J122205.2+302319 relative to a linear ephemeris, for both reductions and both bands. The symbols show the original season-phase measurements after subtraction of their error-weighted mean in each light curve; the error bars give the original formal phase uncertainties. The curves show the phase drift expected from gravitational-wave decay of a detached 9.70-minute binary with a 0.8\,$M_\odot$ primary and companions of 0.2 (dashed) and 1.0 (dotted) $M_\odot$, after subtraction of a linear ephemeris fitted with uniform weight over the illustrated time interval. The curves are illustrative, not fits to the data; the constraints on $\dot P$ come from the direct light-curve fits. \label{fig:oc}}
\end{figure*}

As a separate check on the timing, we measured the phase of the fundamental in individual seasons at a fixed frequency for each light curve. Figure~\ref{fig:oc} presents these season phases relative to the constant-period ephemeris, with the error-weighted mean phase of each light curve subtracted.

With the preferred constant-waveform models, the cycle count across the full baseline is well determined. The next-best cycle count is worse by $\Delta\chi^2 = 134$. When the waveform may change freely from season to season (Section~\ref{sec:robust}), an adjacent cycle count lies only $\Delta\chi^2 = 6.7$ above the best fit. The daily-alias frequencies, $f \pm 1$ cycle per day, are worse by $\Delta\chi^2 \geq 56$ in both reductions. Figure~\ref{fig:oc} shows the season phases of both reductions and both bands relative to a linear ephemeris.

The full IRSA $g$ season phases scatter more than their errors allow. To find the cause, we used the 452 exposures that appear in both the IRSA and the ZVAR light curves, which we call the shared exposures. Measured on the shared exposures alone, the season phases of the two reductions agree and show no excess scatter, so the excess comes from the epochs that only IRSA contains. A quadratic ephemeris fits the shared-exposure season phases with $\chi^2 = 5.65$ (IRSA) and 4.24 (ZVAR) for 3 degrees of freedom, and the maximum-likelihood phase jitter is zero.

The season phases in Figure~\ref{fig:oc} appear to scatter about zero in a roughly sinusoidal pattern. Such a pattern could come, for example, from the light-travel time across the orbit of a distant third body. The data do not detect it. The shared-exposure phases comprise six seasons, and the quadratic ephemeris leaves $\chi^2$ values whose probabilities for pure noise are 0.13 (IRSA) and 0.24 (ZVAR). Adding a sinusoid with free amplitude, period and phase to the quadratic ephemeris of these six shared season phases would leave no residual degrees of freedom. The full IRSA $g$ phases show the pattern most clearly, but their excess scatter disappears when restricted to shared exposures. This suggests sensitivity to the sampling or photometric reduction, not proof of an artifact. We cannot establish a periodic timing signal with these measurements; a denser timing series would be needed.

\subsection{Choice of timing model} \label{sec:models}

We fitted four variants of Equation~(\ref{eq:model}). Model A is a constant sinusoid ($A_2 = 0$). Model A2 adds a first harmonic with constant $A_2$ and $\psi_2$. Model Bamp has $A_2 = 0$ and lets $A_1$ differ from season to season. Model B combines both extensions: $A_1$, $A_2$ and $\psi_2$ differ from season to season, while $\psi_1$, the phase of the fundamental, stays common to all seasons. Each model also fits $f_0$ and $\dot f$. Models A2 and Bamp are not nested in each other, and B constrains the fundamental phase. We therefore compare the models with the Akaike and Bayesian information criteria (AIC and BIC) rather than with formal nested tests (Table~\ref{tab:models}).

\begin{deluxetable}{lcccccc}
\tablecaption{Timing models for J1222+3023\label{tab:models}}
\tablehead{\colhead{Data} & \colhead{$N$, seasons} & \colhead{$\Delta$BIC} & \colhead{$\Delta$BIC} & \colhead{$\Delta$BIC} & \colhead{$\Delta$BIC} & \colhead{$\Delta$AIC} \\
\colhead{} & \colhead{} & \colhead{(A)} & \colhead{(A2)} & \colhead{(Bamp)} & \colhead{(B)} & \colhead{(B)}}
\startdata
IRSA $g$ & 691, 9 & 0 & 9.5 & 41.8 & 140.6 & 27.2 \\
ZVAR $g$ & 484, 6 & 49.0 & 0 & 69.7 & 63.3 & 4.7 \\
IRSA $r$ & 659, 10 & 0 & 9.4 & 43.5 & 157.4 & 31.7 \\
ZVAR $r$ & 537, 4 & 10.3 & 0 & 17.5 & 42.7 & 8.5 \\
\enddata
\tablecomments{$\Delta$BIC is given relative to the preferred model in each data set, and $\Delta$AIC for model B relative to the model preferred by AIC. By AIC, models A and A2 differ by only 0.4 in both IRSA bands.}
\end{deluxetable}

Both criteria prefer a constant waveform in every data set and never require independent seasonal waveforms (model B). The ZVAR photometry favors a constant first harmonic. The IRSA photometry favors a simpler model by BIC, while AIC hardly distinguishes these two models. We therefore adopt model A for IRSA and model A2 for ZVAR.

\subsection{The period derivative}

We estimated errors by resampling whole nights with replacement, 300 times. With the preferred models no resample changes the cycle count. The period derivative is $\dot P = (-0.05 \pm 2.0) \times 10^{-12}$\,s\,s$^{-1}$ for IRSA $g$ and $(-0.8 \pm 2.5) \times 10^{-12}$\,s\,s$^{-1}$ for ZVAR $g$, both consistent with zero.

For a circular orbit decaying by gravitational radiation alone \citep{Peters1964},
\begin{equation}
\dot P = -\frac{96}{5}\,(2\pi)^{8/3}\left(\frac{G\mathcal{M}}{c^{3}}\right)^{5/3} P^{-5/3},
\end{equation}
where $P$ is the orbital period and
\begin{equation}
\mathcal{M} = \frac{(M_1 M_2)^{3/5}}{(M_1+M_2)^{1/5}}
\end{equation}
is the chirp mass. For a 0.8\,$M_\odot$ primary and a 9.70-minute orbit, the predicted derivative is $-1.5 \times 10^{-11}$ for a 0.2\,$M_\odot$ companion and $-6.0 \times 10^{-11}$ for a 1.0\,$M_\odot$ companion. We repeated the comparison for primaries of 0.6, 0.8 and 1.0\,$M_\odot$ and companions of 0.2, 0.6 and 1.0\,$M_\odot$. In both reductions, none of the 300 resamples reaches the prediction for any of these nine combinations. For a 19.40-minute orbit with a 0.2\,$M_\odot$ companion, the predicted derivative of the 9.70-minute photometric period is $-1.9 \times 10^{-12}$ to $-2.7 \times 10^{-12}$. This is reached by 30 to 50 IRSA resamples and 59 to 91 ZVAR resamples, so that case is not constrained.

\subsection{Robustness} \label{sec:robust}

A waveform that changes from season to season could shift the fitted phase of each season and so mimic or hide a period change. Although the information criteria do not require it, we therefore repeated the analysis with model B, which gives the waveform the most freedom. In IRSA $g$, 27 of 300 resamples then jump to a neighboring cycle count, and 40 to 44 reach the prediction for a 9.70-minute orbit with a 0.2\,$M_\odot$ companion. Removing the season with only four points leaves 26 of those 27 jumps, so they arise from the freedom of an independent harmonic in every season rather than from that season. An exhaustive grid of the model B $\chi^2$ confirms that the optimizer finds the lowest minimum within the searched range. The only competing minimum within $\Delta\chi^2 = 10$ is at the adjacent cycle count, worse by 6.7.

We also fitted an intermediate model in which the seasonal waveform coefficients scatter about a common waveform with a Gaussian dispersion $\tau$ estimated from the data. For IRSA $g$ the maximum-likelihood value is $\tau = 0$ and the 95\% upper limit is 8.7\,mmag, about 15\% of the fundamental amplitude. At both values no resample changes the cycle count or reaches any of the 9.70-minute predictions.

The timing test assumes that the photometric modulation keeps a fixed phase relative to the orbit. A spot that drifts in longitude, or a waveform that changes in ways our models do not capture, could mask a period change. With that assumption, the timing argues against a detached 9.70-minute double white dwarf. It does not test a 19.40-minute orbit or an accreting system.

\subsection{The amplitude argument}

The amplitude gives an independent test. Consider a 0.8\,$M_\odot$ DA primary with a radius of 0.010\,$R_\odot$, companions of 0.3 to 1.0\,$M_\odot$ and an inclination of 90\arcdeg. For these, at a 9.70-minute orbit, ellipsoidal modulation is only 0.15 to 0.31\,mmag \citep{Morris1993}, Doppler beaming is 4 to 10\,mmag, and irradiation of the companion is at most 3.5\,mmag. Irradiation is largest for the least massive companion and beaming for the most massive one. Summing the three effects for a given companion mass overestimates their combined amplitude, because they peak at different orbital phases. Even so, the sum reaches at most 10.9\,mmag, or 17\% to 19\% of the observed 57 to 67\,mmag. For a 19.40-minute orbit the sum is at most 8.3\,mmag. The detached double white dwarf models considered here therefore cannot produce the signal by these mechanisms, whereas an eclipsing or accreting binary, or rotation of a spotted or magnetic star, could. At 141\,pc, a 9.70-minute double white dwarf would be a very strong LISA source, with a four-year signal-to-noise ratio of 2,000 to 8,000 for companions of 0.2 to 1.0\,$M_\odot$ \citep{Robson2019}. A 19.40-minute binary would still reach 280 to 1,100.

\section{Discussion} \label{sec:discussion}

\subsection{The census of CVs within 150\,pc} \label{sec:census}

Our search covers the region of the Gaia color--magnitude diagram between the white dwarf and main sequences, north of $-31\arcdeg$, and only sources with usable ZTF or ZVAR light curves and astrometry that satisfy the parent selection. Within these limits it finds no secure new CV more luminous than $M_G = 12.2$, where it recovers most known CVs. This does not show that the census of CVs within 150\,pc is complete, because three groups of CVs lie outside its reach. The first is the faint, low-accretion-rate CVs. These are the period bouncers and low-state polars, which our search misses even when they are known, and currently non-accreting (hibernating) systems \citep{Shara1986,Hillman2020}. The second is the CVs that our cuts exclude. These are those whose donors dominate their light, those in unresolved pairs or near bright stars, those with high Gaia RUWE, and those south of $-31\arcdeg$. The third is the CVs among the 18\% of sources without a usable light curve, which are concentrated in crowded fields.

The first group matters most. \citet{Rodriguez2025} found that period bouncers make up 25\% of their X-ray-selected 150\,pc sample and magnetic CVs 35\%. They found two previously unknown systems within 150\,pc, one of them the magnetic period bouncer that our search does not flag. Their space density, $(3.7 \pm 0.7) \times 10^{-6}$\,pc$^{-3}$, is consistent with that of \citet{Pala2020}. \citet{Schwope2026} identified 156 CVs in eROSITA data, most of them new and all beyond 170\,pc. They found that only 54 of them satisfy the full set of selection criteria of \citet{Rodriguez2025}. Any single selection, X-ray or optical, misses real CVs, and our limit applies only to CVs that vary as the known ones do.

The null result bears on a long-standing problem of CV evolution. Traditional population-synthesis models have often predicted CV space densities an order of magnitude or more above the observed ones \citep{Belloni2018}. Many models predict that a large fraction of present-day CVs are period bouncers \citep{GoliaschNelson2015,Belloni2018,Rodriguez2025}. For example, \citet{Belloni2018} predict fractions of 67\% and 76\% for their classical and empirical consequential-angular-momentum-loss prescriptions, respectively. \citet{Pala2020} found a space density below most of these predictions and a period-bouncer fraction of only 7\%, at least five times below the predicted fractions. One way to reconcile the two would be a large population of undiscovered CVs among the brighter, more actively accreting systems. Our search argues against this. Under the assumptions of Section~\ref{sec:limit}, the upper-limit density of missing CVs brighter than $M_G=12.2$ satisfying our selection is only of order 10\% of published local space-density estimates.

Two possible explanations for the remaining discrepancy are particularly relevant. The first is a lower predicted space density. Models with an empirical prescription for consequential angular momentum loss, in which CVs with low-mass white dwarfs become dynamically unstable and merge, reduce the predicted space density substantially \citep{Schreiber2016,Belloni2018}. The second is a large population of faint CVs with very low accretion rates, mostly period bouncers and low-state polars, which our optical search is poorly equipped to detect and which may be underrepresented in the Gaia-selected sample of \citet{Pala2020}. The 25\% period-bouncer fraction of the X-ray-selected sample of \citet{Rodriguez2025}, against 7\% in the sample of \citet{Pala2020}, shows that X-ray selection reaches part of this population. A deep census of these faint systems within 150\,pc, from X-ray surveys and spectroscopy, is now the most direct test of CV evolution models. The bright, optically variable part of the population within our selection appears relatively well sampled, conditional on the assumptions in Section~\ref{sec:limit}.

\subsection{The nature of the six variable white dwarfs} \label{sec:nature}

The six WDs share three properties. They are cool, between 7,600 and 8,800\,K. They are massive, about 0.8\,$M_\odot$, well above the mean WD mass. They vary with periods of half an hour to two hours, or ten minutes in one case. Their temperatures disfavor ordinary ZZ Ceti pulsation (Section~\ref{sec:six}), so rotation and binarity are the main possibilities.

Rotation of a spotted or magnetic white dwarf plausibly explains several of them. Magnetic white dwarfs are on average more massive than non-magnetic ones, and some are probably merger products that were spun up. \citet{Kilic2015} found a 38-minute rotation period, caused by a dark spot, in the massive white dwarf SDSS J152934.98+292801.9. \citet{Manser2023} found a 95.3-minute spin period in the magnetic DAHe star WD J1616+5410, which ZVAR reports at half the spin period. Our periods of 31.6 to 125 minutes fall in the same range. The two objects with unequal alternate minima, J2101+2935 and J1841+5249, behave like WD J1616+5410 and are probably double-humped at 71.3 and 80.7 minutes.

The $g/r$ amplitude ratios can constrain the temperature contrast of a spot under restrictive assumptions. Suppose a spot with temperature $T_{\rm s}$ covers a small fraction $a$ of the visible surface of a blackbody of temperature $T$. Its rotation changes the flux in a band at wavelength $\lambda$ by a fraction proportional to $a\,[B_\lambda(T_{\rm s})/B_\lambda(T) - 1]$, so when the fractional flux perturbation is small in both bands (and the same area modulation applies to both), the magnitude semi-amplitude ratio is given by
\begin{equation}
\frac{A_g}{A_r} \simeq \frac{B_g(T_{\rm s})/B_g(T) - 1}{B_r(T_{\rm s})/B_r(T) - 1}
\end{equation}
It is independent of the modulated area to first order. When $T_{\rm s}$ is close to $T$, the ratio tends to $(\partial \ln B_g/\partial \ln T)/(\partial \ln B_r/\partial \ln T)$, which is 1.28 to 1.30 at the temperatures of our six stars. Spots of larger contrast give a wider range. For illustration, at $T = 8400$\,K and the ZTF effective wavelengths of 4746 and 6366\,\AA, a completely dark spot gives 1.00, a spot at $0.75\,T$ gives 1.16, and hot spots at $1.5\,T$, $2\,T$, $3\,T$ and $10\,T$ give 1.47, 1.58, 1.70 and 1.88, respectively. The limiting ratio as $T_{\rm s}$ becomes very large is about 1.95 at this photospheric temperature. These illustrative monochromatic values are not synthetic ZTF photometry. Within their uncertainties, the observed ratios are compatible with this simple range. If the modulations are produced only by blackbody spots, the central values for J1208+2343 ($1.02\pm0.13$) favor a cool spot, while those for J2101+2935 ($1.49\pm0.08$) and J1841+5249 ($1.92\pm0.23$) favor hot regions. J1222+3023 ($1.57\pm0.23$) is less constraining. The ratios alone do not require a particular spot temperature, especially for the double-humped objects where the measured amplitudes describe a harmonic rather than necessarily the full modulation. A very hot region on a cool white dwarf would require an energy source, such as accretion or magnetic dissipation.

Several effects can change these ratios. Real hydrogen atmospheres are not blackbodies, and the Balmer lines and the Balmer jump respond to temperature differently from the continuum, so the ratio for a given contrast differs from the blackbody value. In a magnetic white dwarf, Zeeman splitting changes the strength and shape of the Balmer lines over the surface, and a magnetic spot can modulate the line opacity in one band more than in the other, independently of temperature. Emission from a heated region, as in the magnetic DAHe stars \citep{Manser2023}, can enhance the $r$ modulation through H$\alpha$, potentially lowering the ratio if the line modulation is in phase with the continuum. Finally, light from an unresolved red companion dilutes the $r$-band modulation more than the $g$-band modulation and raises the ratio. The colors alone therefore cannot identify the mechanism in each star. Phase-resolved spectroscopy can help distinguish these possibilities by showing whether the modulation occurs in the continuum, absorption lines, or emission lines (Section~\ref{sec:followup}).

Binarity is not excluded for any object, although the timing and amplitude measurements strongly disfavor the particular detached-binary interpretation tested in Section~\ref{sec:timing}. A low-mass companion could produce reflection or ellipsoidal modulation at the longer periods. J0901+3846, with its double-humped light curve and an uncertain DC+M: spectral classification, warrants a direct test for binarity.

The case of J1222+3023 is more constrained. Its amplitude is far too large for the ellipsoidal, beaming and irradiation mechanisms in our detached double white dwarf models, and its period is stable to a degree that argues against a detached 9.70-minute orbit. A 9.70-minute spin would not be unprecedented. Apparently isolated white dwarfs are known to rotate with periods of 70.32\,s \citep{Kilic2021}, 317.278\,s \citep{Reding2020}, 353.456\,s \citep{Pshirkov2020} and 6.94 minutes \citep{Caiazzo2021}. The closest analog to J1222+3023 is SDSS J125230.93$-$023417.7. For this star \citet{Reding2020} derived $T_{\rm eff} = 8237 \pm 206$\,K, within the range of our six, and modulated Zeeman-split Balmer emission from a 5.0\,MG magnetic spot fixes its 317\,s period as the rotation period. The other three are ultramassive. J1222+3023 is therefore unusual not for its period but for a coherent, large-amplitude modulation in a cool, apparently isolated DA white dwarf of about 0.8\,$M_\odot$. The cause of this modulation is not yet known. An eclipsing or accreting ultracompact binary, or a 19.40-minute orbit, remains possible. The nature of this star is the most important open question in this paper.

\subsection{Comparison with other white dwarf variability surveys}

\citet{Lin2026} found that most white-dwarf-locus candidates in their sample have amplitudes that exceed ellipsoidal limits by orders of magnitude, and they proposed rotation as an alternative. J1222+3023 fits that pattern. Our smaller sample is restricted to nearby stars. We have measured false-positive rates for controls and recovery of injected signals, and checked each period against a second photometric reduction. \citet{Jestin2026} vetted Gaia DR3 variable white dwarfs with ZTF and found 141 periodic objects, but none of our six is among them. None of our six has Gaia DR3 epoch photometry, which was released mainly for sources that Gaia classified as variable. ZVAR therefore finds variables that the Gaia-selected surveys miss.

\subsection{Limitations of the period search, and why it found no CVs} \label{sec:nocv}

The six objects do not constitute a complete census. The period search recovers at most about 60\% of sinusoids with semi-amplitudes of 30 to 100\,mmag, much less for fainter stars and smaller amplitudes, and few eclipses. It examined only 251 targets selected from ZVAR rather than the whole archive. It found no secure new CVs for three reasons. First, the CVs among our targets were already known. Second, a period search misses many CVs because flickering and outbursts dominate their light curves. Third, our targets had to have a significant ZVAR period to enter the sample (Appendix~\ref{app:reliability}). The variability search of Section~\ref{sec:cvsearch} was designed to avoid all three problems. That it too found no secure new CVs shows that the null result of the period search was not only a matter of method. Among CVs brighter than $M_G = 12.2$ in the part of the color--magnitude diagram where most CVs lie, ZTF finds few undiscovered ones within 150\,pc. The six periods are listed in ZVAR DR1. Our contribution is to have vetted and characterized them and measured the reliability of the search. A much larger and more complete sample would be needed to derive a reliable space density of rotating white dwarfs or of ultracompact binaries.

\subsection{Follow-up} \label{sec:followup}

For the six white dwarfs with short periods, three observations would settle most of the open questions. First, high-cadence photometry (30\,s or faster) of J1222+3023 over two to three hours in two bands would confirm the period, measure the waveform, and test for unequal minima at 19.40 minutes. Second, phase-resolved spectroscopy would separate binaries from rotators. A double white dwarf at these periods has radial-velocity amplitudes of hundreds of km\,s$^{-1}$, while a magnetic rotator shows Zeeman structure that changes with phase. For J2101+2935 and J1841+5249 the spectroscopy should cover 71 and 81 minutes. Third, spectropolarimetry would test for magnetic fields, although a non-detection would not rule out rotation. \citet{Kilic2015} found no Zeeman splitting in the 38-minute rotator SDSS J152934.98+292801.9 and set an upper limit of 70\,kG on its field. A spectrum of J0843+5332 deserves priority, because an accreting system would change its interpretation.

\section{Conclusions} \label{sec:conclusions}

We searched the ZTF and ZVAR light curves of 11,732 of the 14,379 Gaia sources within 150\,pc in the part of the color--magnitude diagram where CVs lie for outbursts and excess scatter. We found no secure new CVs. We tested the search on a reference sample of 29 confirmed CVs and AM CVn stars in the same region, drawn from four catalogs. It keeps 20 of the 25 objects brighter than $M_G = 12.2$, including six WZ Sge-type dwarf novae that had no outburst during the survey. It keeps none of the 4 fainter ones. It therefore probes only the brighter, more variable part of the local CV population. It has no demonstrated ability to recover the faintest, low-accretion-rate CVs, including some of the period bouncers that X-ray surveys are now finding. Under the assumptions of Section~\ref{sec:limit}, the density of undiscovered systems brighter than $M_G=12.2$ in the sampled color--magnitude region is of order $4\times10^{-7}$\,pc$^{-3}$ or less, about 10\% of published local CV densities. A large missing population of similarly variable bright CVs in that region is therefore unlikely to explain the discrepancy with traditional population-synthesis predictions. This result does not constrain weakly variable or otherwise excluded systems. Spectroscopy of the 23 white dwarfs that survive our cuts would show whether any of them is an unrecognized CV. Nearly all other flagged sources are blends, sources with spurious parallaxes, or white dwarfs whose ZTF photometry is contaminated by a bright wide companion 6 to 11\arcsec\ away. A ZTF search for faint variables near bright stars must reject these explicitly, and the cuts that do so also remove some real CVs.

We also vetted the ZVAR DR1 periods of 251 nearby white dwarfs and WD+MS candidates. We set the significance thresholds empirically with 1,619 comparison stars and measured completeness with 811 usable injected signals. We split the comparison stars repeatedly into two halves, set the thresholds on one half and counted false detections in the other. Measured in this way, the false-positive rate for classes A and B together is about 0.1\% among controls without significant ZVAR periods, not among the preselected targets. About half of the injected sinusoids with semi-amplitudes of 50 to 100\,mmag are recovered, none of the 174 below 10\,mmag, and few eclipses.

Six white dwarfs within 150\,pc, with no published variability, have reproducible periods of 9.70, 31.59, 35.66, 40.33, 123.0 and 124.9 minutes. Two of them are probably double-humped at 71.3 and 80.7 minutes. All six have cool, relatively massive hydrogen-atmosphere solutions, so ordinary ZZ Ceti pulsation is strongly disfavored. Their amplitudes and colors differ enough that they may not share one mechanism; a simple thermal-spot model can accommodate the ratios but does not uniquely determine the contrasts or mechanisms.

The 9.70-minute signal of GALEX J122205.2+302319 is coherent over seven years, and its amplitude is too large for ellipsoidal modulation in a detached double white dwarf. If the photometric period traces the orbit, its period derivative is inconsistent with gravitational-wave decay of a detached 9.70-minute binary. However, a 19.40-minute orbit, an accreting binary, and a rapidly rotating magnetic white dwarf all remain possible.

While the period search found no secure new CV, the eight CVs and CV candidates among its targets were already known, and ZVAR's period search recovers the orbital period of only 7 of the 26 known CVs within 150\,pc that it covers (including cases where it reports half the orbital period). A search for optically variable CVs in ZTF should therefore use outbursts and excess scatter in addition to periodicity.

We also found that forced photometry at a fixed position makes high-proper-motion stars appear to fade. Users of ZVAR light curves of nearby white dwarfs should correct for this.

Spectroscopy of all six short-period white dwarfs is feasible on 8\,m telescopes. Time-resolved spectroscopy and polarimetry, especially of the two stars fainter than $G = 19$, will reveal their nature.

\begin{acknowledgments}
Based on observations obtained with the Samuel Oschin Telescope 48-inch and the 60-inch Telescope at the Palomar Observatory as part of the Zwicky Transient Facility project. ZTF is supported by the National Science Foundation under Grants No. AST-1440341, AST-2034437, and currently Award AST-2407588. ZTF receives additional funding from the ZTF partnership. Operations are conducted by Caltech's Optical Observatory (COO), Caltech/IPAC, and the University of Washington at Seattle, USA. The ZTF forced-photometry service was funded under the Heising-Simons Foundation grant \#12540303 (PI: Graham). This work uses the ZTF Variability Archive (ZVAR DR1). This research used the NASA/IPAC Infrared Science Archive, data from the European Space Agency mission Gaia processed by the Gaia Data Processing and Analysis Consortium, the SIMBAD and VizieR services at CDS, the GAVO Data Center, SDSS DR18, LAMOST DR11, and the AAVSO International Variable Star Index (VSX). Guoshoujing Telescope (LAMOST) is a National Major Scientific Project built by the Chinese Academy of Sciences. Funding for the project has been provided by the National Development and Reform Commission, and LAMOST is operated and managed by the National Astronomical Observatories, Chinese Academy of Sciences. We thank the referee for a careful and constructive report.
\end{acknowledgments}

\facilities{PO:1.2m, Gaia, IRSA, Sloan, LAMOST}

\software{astropy, numpy, scipy, pandas, matplotlib, nifty-ls, pyvo}

\section*{Data availability}
The ZVAR DR1 light curves are available from the ZVAR archive, and the IRSA light curves from the NASA/IPAC Infrared Science Archive. The scripts, input tables and derived light curves are available from the author on request.

\appendix

\section{Details of the CV search} \label{app:cv}

\textit{Gaia selection.} We queried Gaia DR3 in slices of parallax and applied the cuts of Section~\ref{sec:cvsearch} locally. Absolute magnitudes use $M_G = G + 5\log_{10}(\varpi/100)$ with $\varpi$ in mas and no extinction correction, which is small within 150\,pc.

\textit{ZTF statistics.} We uploaded the Gaia positions, propagated to epoch 2020.0, to the IRSA table of ZTF DR24 objects and kept matches within 2\arcsec. The outburst amplitude is $A_{\rm out} = m_{\rm med} - m_{\rm min}$. When only one band has statistics, the outburst flag requires $A_{\rm out} > 1.0$\,mag and a brightening of the 5th percentile by more than 0.3\,mag. For the scatter flag we computed $S = \sigma_{\rm rms}/\sigma_{\rm med}$, the ratio of the rms of the light curve to the median error. We converted $\log S$ to a robust $z$-score against all sources in the same band and the same 0.5\,mag bin of median magnitude, using the median and 1.4826 times the median absolute deviation. The factor $1.4826 = 1/\Phi^{-1}(3/4)$, where $\Phi$ is the standard normal cumulative distribution function, makes the scaled median absolute deviation a consistent estimator of the standard deviation of a Gaussian population. The scatter flag requires $z > 4$ in both bands, or $z > 5$ when only one band has statistics.

\textit{ZVAR photometry.} ZVAR identifies sources by their Pan-STARRS1 object identifiers. We took these from the Gaia DR2 to Pan-STARRS1 best-neighbor table \citep{Marrese2019}, matching Gaia DR3 to DR2 by identifier or, where the identifier changed, by position within 1\arcsec\ and $|\Delta G| < 0.5$. We also used the ZVAR crossmatch with Gaia within 2\arcsec. Where both gave an identifier, they agree for 372 of 384 sources. For the outburst test we used epochs without warning flags. A source is flagged if a night with at least two epochs is more than 1.0\,mag brighter than the median, or if at least two epochs in either band are more than 1.5\,mag brighter than the band median. The second criterion catches outbursts that have only one good epoch per night, as for the 2021 superoutburst of V627 Peg.

\textit{Reference sample.} We cross-matched the CVs of \citet{Ritter2003} to Gaia DR3. The parent-sample selection of Section~\ref{sec:cvsearch}, including its parallax limit of 6.667\,mas, was applied to the union of the five lists. We resolved the names of the \citet{Pala2020} sample in SIMBAD to Gaia DR3 identifiers, and matched the \citet{Rodriguez2025} sample to the nearest Gaia DR3 source with a parallax above 5\,mas within 10\arcsec\ of the position in its eROSITA name. We queried SIMBAD for objects of type CV* or No* with a parallax above 6\,mas, and downloaded the VSX entries of types UG, NL, AM, DQ, CV, IBWD and N (excluding types NON-CV and NSIN). We matched these within 3\arcsec\ to the Gaia positions of the parent selection at epochs 2016.0 and 2000.0. One member of the \citet{Pala2020} sample, Gaia J051903.99+630340.4, is not resolved by SIMBAD and was added by its Gaia DR3 identifier.

\textit{Identification and vetting.} We matched the flagged sources to SIMBAD by Gaia DR3 identifier and to VSX within 3\arcsec. Blends have a Gaia neighbor within 5\arcsec\ less than 2\,mag fainter. The bright-star veto removes sources with any Gaia source of $G < 12$ within 15\arcsec. We searched LAMOST DR11 and SDSS DR18 within 3\arcsec\ of each candidate for spectra.

\section{Reliability and completeness} \label{app:reliability}

\subsection{False positives}

No white dwarf control reaches class A or B (0 of 807; 95\% upper limit 0.47\%), and one WD+MS control reaches class A (1 of 812). The thresholds are set from the same controls, so we also estimated the false-positive rate out of sample. We split the controls 200 times at random into calibration and test halves, set thresholds on the calibration half, and counted classes in the test half, whose stars played no part in setting the thresholds. The median rate is 0.12\% for class A or B and 1.1\% for classes A to C. These rates apply to stars without significant ZVAR periods rather than to targets selected because ZVAR found a period, so we ran two further tests. First, we permuted the magnitudes of each target's own light curve within each band, season, field and CCD quadrant. This destroys any signal but keeps the cadence, the noise distribution and the outliers, although not correlated noise. None of the 502 permuted (null) light curves reaches class A or B. Second, of the 17 controls whose full-data peak passes the threshold, only 1 is reproduced in both halves (6\%; 95\% interval 1 to 27\%), compared with 57 of the 91 targets that pass the full-data threshold. Neither test gives a rigorous bound on the number of false detections among the targets, and the separate IRSA photometric reduction is the stronger check (Appendix~\ref{app:irsa}). The numbers of targets in each class are: A, 56; B, 1; Bp, 9; C, 25; D, 1; E, 4; F, 6; G, 2; and H, 147. A night-block bootstrap of the targets gives 50 to 64 class A or B objects (16th to 84th percentiles).

\subsection{Injected sinusoids}

\begin{figure*}
\centering
\includegraphics[width=\textwidth]{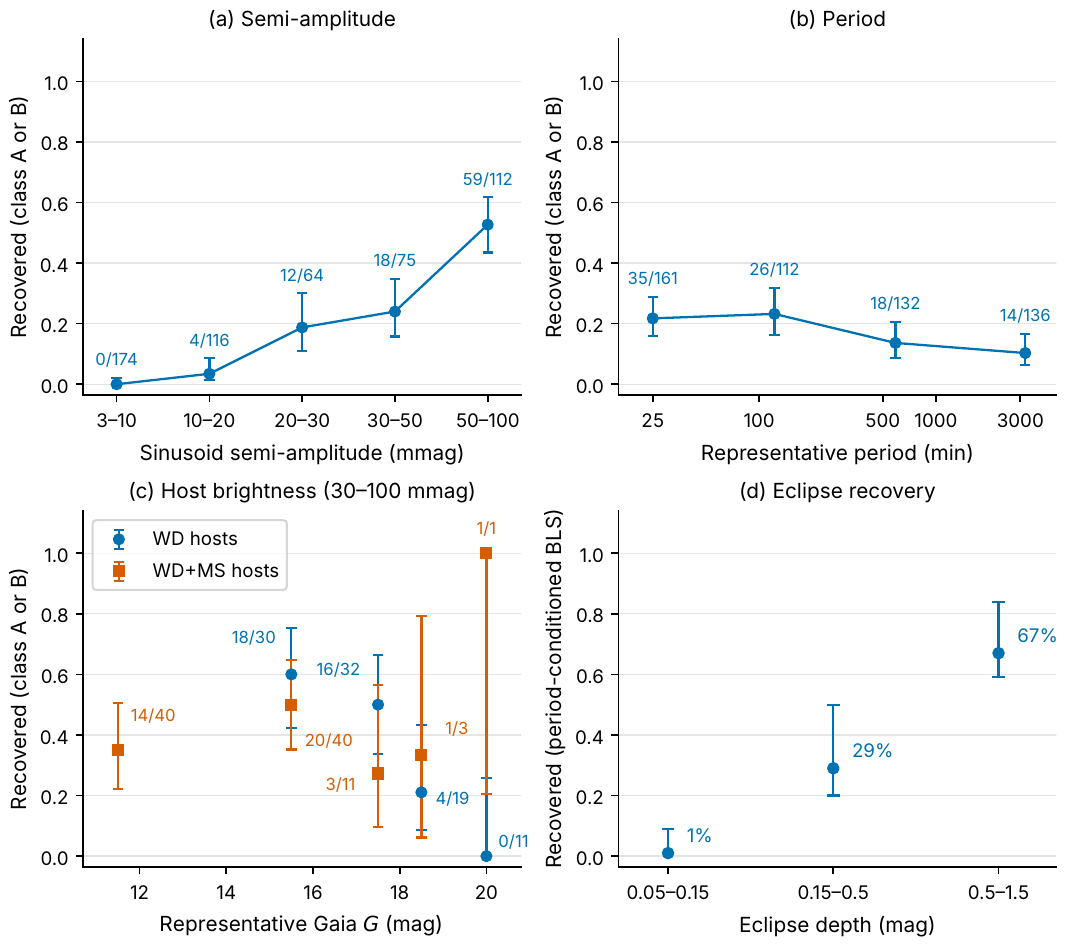}
\caption{Recovery of injected signals. (a) Sinusoids by semi-amplitude, (b) by representative period and (c) by representative Gaia $G$ of the host for semi-amplitudes of 30 to 100\,mmag, with white dwarf hosts (circles) and WD+MS hosts (squares) shown separately; recovery means class A or B. The points in (b) and (c) represent bins, not measurements at individual periods or magnitudes. Numbers give recovered over injected, and error bars in (a)--(c) are Wilson 95\% intervals. (d) Box-shaped eclipses recovered by the period-conditioned box least squares (BLS) test alone. Error bars in (d) give the ranges obtained by varying the BLS threshold in the bootstrap (Section~\ref{app:eclipse}), not binomial intervals. \label{fig:eff}}
\end{figure*}

We attempted 600 sinusoidal injections into control light curves, with semi-amplitudes from 3 to 100\,mmag and periods from 10 minutes to 5 days. For 59 injections there were insufficient usable data for classification, leaving 541. The period-search pipeline requires at least 30 usable points in a band. Table~\ref{tab:inj} and Figure~\ref{fig:eff} give the fraction recovered in class A or B. None of the 174 sinusoids below 10\,mmag is recovered, about half are recovered at 50 to 100\,mmag, and recovery also falls with period and with faintness. Every recovered sinusoid is phase coherent, so for strictly periodic signals class B does not occur.

\begin{deluxetable}{cccc}
\tablecaption{Recovery of injected sinusoids, all periods and hosts\label{tab:inj}}
\tablehead{\colhead{Semi-amplitude} & \colhead{Injected} & \colhead{Class A or B} & \colhead{Fraction} \\ \colhead{(mmag)} & \colhead{} & \colhead{} & \colhead{(95\% interval)}}
\startdata
3--10 & 174 & 0 & 0\% (0--2.2\%) \\
10--20 & 116 & 4 & 3.4\% (1.3--8.5\%) \\
20--30 & 64 & 12 & 19\% (11--30\%) \\
30--50 & 75 & 18 & 24\% (16--35\%) \\
50--100 & 112 & 59 & 53\% (44--62\%) \\
\enddata
\tablecomments{Intervals are Wilson 95\% intervals.}
\end{deluxetable}

For white dwarf hosts and semi-amplitudes of 30 to 100\,mmag, recovery is 60\% (18 of 30) at $G = 14$--17, 50\% (16 of 32) at $G = 17$--18, 21\% (4 of 19) at $G = 18$--19, and 0 of 11 fainter than $G = 19$. Four of our six candidates have $G = 18.0$ to 18.7 and two are fainter than $G = 19.0$, where the search is already losing efficiency, so similar objects are certainly being missed.

\subsection{Injected eclipses} \label{app:eclipse}

We injected 270 box-shaped eclipses, with depths of 0.05 to 1.5\,mag, into usable control light curves. The class scheme is designed for quasi-sinusoidal signals and recovers few injected eclipses (5 of 270 reach classes A to C), because a narrow eclipse spreads its power over many harmonics. A box least squares search \citep{Kovacs2002} evaluated at the injected period or twice it, which is easier than a blind search, recovers 1\%, 29\% and 67\% of eclipses with depths of 0.05 to 0.15, 0.15 to 0.5 and 0.5 to 1.5\,mag. Its threshold comes from only 147 white dwarf and 135 WD+MS controls and is therefore uncertain. The bootstrap range of the threshold gives 1 to 9\%, 20 to 50\% and 59 to 84\%, respectively (Figure~\ref{fig:eff}d). These are period-conditioned BLS recovery rates and threshold-sensitivity ranges, not blind detection efficiencies or Wilson binomial intervals. The present search says little about eclipsing systems.

\subsection{Known objects}

The pipeline recovers known variables correctly. The ZZ Ceti stars GALEX J235010.2+201916 and SBSS 1452+600 have the ZTF periods of \citet{Guidry2021}. For the magnetic white dwarf WD J1616+5410, for which ZVAR reports half the 95.3-minute spin period, our test for unequal minima recovers the full spin period. One known short-period rotator is among our targets. WD J1832+0856 (GALEX J183202.8+085635) varies with the 353.456\,s period found by \citet{Pshirkov2020}, but ZVAR reports 352.73\,s, a frequency 0.5 cycles per day higher. In both reductions and both bands, ZTF has more power at 352.73\,s than at 353.456\,s, but every peak lies far below our threshold ($Z \leq 33$ against 101.6). The star is therefore in class H and we do not regard the ZTF period as established. For all 13 known eclipsing binaries in the preselected targets, the candidate period is the published period (6 objects) or half of it (7 objects); this does not imply completeness for eclipsing binaries. Our targets include seven known CVs (WZ Sge, V455 And, HT Cas, V2301 Oph, VV Pup, WX LMi and VSSP J210634.84+723116.1) and one cataloged CV candidate (ATO J026.6489+49.2452). For all eight, the ZVAR period is the published orbital period or half of it, but only WZ Sge and ATO J026.6489+49.2452 reach class A. Of the 42 CVs within 150\,pc listed by \citet{Pala2020}, 26 are in ZVAR, and for only 7 of the 26 is the ZVAR best period the orbital period or half of it. Only 6 pass the cuts used to build our target list, and U Gem, SS Cyg and AE Aqr have no ZVAR period candidate at all. CV light curves are dominated by flickering and outbursts, which a periodogram treats as noise, so a period search finds few CVs.

\section{Aliases, neighbors and the second reduction} \label{app:irsa}

For every target reproduced in either reduction (class A or B in ZVAR or IRSA; 91 objects and 362 light curves), we computed the spectral window $W(f)=|\sum_j \exp(2\pi i f t_j)|^2/N^2$ at the signal frequency $f$, and flagged light curves with $W(f)>0.05$. Only 6 of the 362 light curves exceed this value, none of them for the six white dwarfs of Section~\ref{sec:six}. We also compared the periodogram power at $f$ with the strongest competing alias peaks, including the daily aliases at $f\pm1$ and $f\pm2$ cycles per day (searched within 0.05 cycles per day of those daily-alias frequencies). For each of the six white dwarfs, the archived object-level ratios of signal power to strongest alias power range from 1.28 to 1.90 across the two reductions. Only one target, a WD+MS candidate with a period of 613.5 minutes (Gaia DR3 1875218906534992512), has a daily alias stronger than $f$ in both reductions, and we regard its period as ambiguous. Separately, we checked candidate frequencies against the list of known alias frequencies, with tolerances of 0.006 cycles per day below 30 cycles per day and 0.020 cycles per day at higher frequencies. For each candidate we searched Gaia DR3 for neighbors within 12\arcsec\ and brighter than $G = 20.5$, extracted the IRSA light curve of each neighbor, and checked whether it carries the signal more strongly than the target.

We reran the full analysis on the IRSA light curves, with separate IRSA thresholds calibrated in the same way from the IRSA light curves of the controls. Of the 57 class A and B targets, 56 have their highest IRSA peak at the ZVAR frequency, and 40 exceed the IRSA threshold there. All 25 class C targets have their highest IRSA peak at the ZVAR frequency. Among 150 white dwarf controls, none shows the same agreement by chance. Among 150 WD+MS controls, 17 do, because many of those stars are genuinely variable.

\end{document}